# A PERMISSIONED BLOCKCHAIN-BASED DECENTRALISED LAND REGISTRY SYSTEM USING HYPERLEDGER FABRIC AND IPFS

HYPERLEDGER FABRIC VE IPFS KULLANILARAK GELİŞTİRİLMİŞ, İZİNLİ BLOKZİNCİRİ TABANLI MERKEZİYETSİZ BİR TAPU SİCİL SİSTEMİ

**Tuğçe ERDOĞAN**
Düzce University, Institute of Graduate Studies, Konuralp, Düzce.
**ORCID:** 0009-0006-8481-1303

**Hüseyin BODUR**
Assist. Prof. Dr., Düzce University, Department of Computer Engineering, Konuralp, Düzce.
**ORCID:** 0000-0002-2815-3397

## ABSTRACT

Land registry systems are critical e-government services for protecting property rights and ensuring transaction security. Traditional centralised, database-based systems have significant disadvantages, such as a single point of failure, the risk of data manipulation, and limited auditability. This study proposes a permissioned, blockchain-based, decentralised land registry system integrating Hyperledger Fabric and InterPlanetary File System (IPFS) technologies. Large land deed documents are stored on IPFS, while content identifiers (CIDs) and transaction metadata are kept in the Hyperledger Fabric ledger. A working, web-based prototype has been developed to demonstrate the feasibility of the proposed architecture. In addition, a formal security model has been created for the system; document integrity and record accuracy have been formally analysed and supported by functional validation tests. The results demonstrate that the proposed approach offers a secure and feasible digital land registry infrastructure.

## ÖZET

Tapu sicil sistemleri mülkiyet haklarının korunması ve işlem güvenliğinin sağlanması açısından kritik öneme sahip e-devlet hizmetleridir. Geleneksel, merkezi ve veritabanı tabanlı sistemler tek bir hata noktasının bulunması, veri manipülasyonu riski ve denetlenebilirliğin sınırlı olması gibi önemli dezavantajlara sahiptir. Bu çalışma; Hyperledger Fabric ve InterPlanetary File System (IPFS) teknolojilerini entegre eden, izinli blokzinciri tabanlı ve merkeziyetsiz bir tapu sicil sistemi önermektedir. Büyük tapu belgeleri IPFS üzerinde depolanırken, içerik tanımlayıcıları ve işlem meta verileri Hyperledger Fabric defterinde tutulmaktadır. Önerilen mimarinin uygulanabilirliğini göstermek amacıyla, web tabanlı ve işlevsel bir prototip geliştirilmiştir. Ayrıca, sistem için biçimsel bir güvenlik modeli oluşturulmuş; belge bütünlüğü ve kayıt doğruluğu biçimsel olarak analiz edilmiş ve işlevsel doğrulama testleriyle desteklenmiştir. Elde edilen sonuçlar, önerilen yaklaşımın güvenli ve uygulanabilir bir dijital tapu sicil altyapısı sunduğunu ortaya koymaktadır.

## I. INTRODUCTION

Land registry systems are among the most critical e-government services for protecting property rights, ensuring secure real estate transfer transactions, and guaranteeing the accuracy of legal records. Although many countries have digitised land registry transactions, these systems largely rely on centralised databases. While centralised architectures provide high performance, they introduce significant security problems such as single points of failure, unauthorised data modification, limited auditability, and the need for inter-institutional trust.

In recent years, blockchain technology has emerged as a promising alternative for reliable data management in public services, thanks to its immutable record structure, distributed consensus mechanism, and cryptographic verification features. Blockchain-based solutions have been proposed, particularly in critical areas such as land registry, health records, electronic voting, and supply chain management. However, a significant portion of current studies focuses on public networks like Ethereum, and fails to adequately address transaction costs, data privacy, and the authorisation requirements of public institutions. Moreover, storing large title deeds, cadastral documents, and official records directly on the blockchain increases storage costs and negatively affects system performance. Therefore, integrated architectures that address both on-chain and off-chain document management are needed. Furthermore, many systems proposed in the literature focus only on storing property records and do not holistically model the multi-actor workflows involved in actual title deed processes, such as cadastral registration, sales applications, buyer approvals, payment verification, institutional checks, and official approvals. This study proposes a permissioned blockchain-based decentralised land registry system using Hyperledger Fabric and IPFS technologies. The proposed architecture manages all stages of the title deed transfer process securely and traceably through smart contracts; it stores large documents on IPFS while maintaining their CIDs in the Hyperledger Fabric ledger, ensuring both document integrity and the immutability of transaction history. In addition, a web-based prototype operating with Node.js, Express, Hyperledger Fabric, and IPFS technologies has been developed in line with the proposed architecture. Furthermore, this study not only proposes a hybrid blockchain architecture but also presents a formal security model for the system. Security assumptions are defined based on the SHA-256 hash function, the IPFS content addressing mechanism, and Hyperledger Fabric’s permissioned blockchain infrastructure; document integrity and registration correctness are formally analysed. The theoretical results are supported by functional validation scenarios performed on the developed web-based prototype, thereby validating the security features of the proposed architecture both analytically and practically.

The main contributions of this study are as follows:

- A permissioned blockchain-based land registry architecture integrating Hyperledger Fabric and IPFS technologies is proposed.
- A multi-actor workflow covering the land transfer process is modelled using smart contracts.
- On-chain records and off-chain document management are integrated to reduce on-chain storage overhead while preserving document integrity.
- A working web-based prototype is developed to demonstrate the feasibility of the proposed architecture.

The remainder of this paper is organised as follows. Section II reviews related work and identifies the research gaps. Section III presents the proposed architecture, system model, and transaction workflow. Section IV presents the formal security analysis, functional validation, and security discussion. Finally, Section V concludes the paper and outlines future work.

## II. RELATED WORK AND RESEARCH GAP

Distributed Ledger Technologies (DLT) and blockchain have been widely used in many application areas in recent years due to their ability to provide reliable data sharing, immutable record structures, and distributed consensus mechanisms without the need for a central authority. Zheng et al. (2017) examined the architecture, consensus algorithms, and future research directions of blockchain technology. Casino et al. (2019) systematically evaluated the use of blockchain in different application areas and identified research gaps in enterprise applications.

Elisa et al. (2020, 2023) proposed architectures that provide secure data sharing, privacy, and role-based access control in blockchain-based e-government systems. Similarly, Akkad and Bodur (2025) implemented secure management of country entry–exit records with a permissioned blockchain-based GateChain architecture. Secure digital transactions have also been investigated through quantum communication approaches.

Çelik and Bodur (2026) proposed a centralised e-payment protocol combining superdense coding-based communication with symmetric encryption. Their work focuses on payment communication security, whereas the present study addresses document integrity and traceable land registry records through Hyperledger Fabric and IPFS. In the context of secure satellite communications, Bodur (2026) evaluated adaptive quantum key distribution under atmospheric fading and time-dependent noise.

Land registry and land management are important application areas of blockchain technology. Previous studies have shown that blockchain technology offers significant advantages in terms of record integrity, transaction security, transparency, and smart contract-based process management (Alam et al., 2022; K. S. and Sarath, 2020; Shahariar et al., 2023; Stefanovic et al., 2022). However, most of these studies have focused only on securely storing property records; they have not addressed end-to-end land registry workflows, including cadastral registration, sales application, buyer confirmation, payment verification, institutional controls, and official approval, in an integrated manner.

In enterprise applications, permissioned blockchain platforms are coming to the forefront due to authentication, access control, and high security requirements. Hyperledger Fabric is one of the key platforms that meets these requirements thanks to its membership service provider (MSP), role-based authorisation, and modular architecture (Androulaki et al., 2018; Hyperledger Foundation, n.d.). Furthermore, Klenik and Kocsis (2021) demonstrated that Hyperledger Fabric has the processing capacity to support enterprise workloads, while Borse et al. (2022) stated that permissioned blockchain offers advantages over public blockchains in terms of transparency and transaction traceability in land registry systems. On the other hand, storing large documents directly on the blockchain increases storage costs. IPFS, developed by Benet (2014), provides distributed document storage with content-based addressing, while Rahalkar and Gujar (2019) showed that using blockchain and IPFS together significantly reduces the on-chain storage load.

Applications of blockchain technology in different fields such as agriculture and food supply chains (Kamilaris et al., 2019), electronic voting (Gandhi et al., 2022), and health systems (Bodur and Al Yaseen, 2024a, 2024b; Zhang et al., 2021) show that secure data sharing, access control, and immutable record management are critical requirements. These security principles are directly applicable to digital land registry systems as well. Taken together, the studies in the literature reveal three main research gaps. Firstly, much of the existing research focuses solely on secure record storage and does not holistically model the multi-actor workflows involved in actual land registry processes. Secondly, studies that address on-chain transaction records and off-chain document management together are limited. Thirdly, there are very few feasible studies that combine Hyperledger Fabric, IPFS, smart contracts, and a working prototype within the same architecture.

This study proposes a permissioned blockchain-based decentralised land registry system integrating Hyperledger Fabric and IPFS technologies to address these research gaps; the proposed architecture is validated through formal security analysis and a working web-based prototype.

## III. PROPOSED ARCHITECTURE

This study proposes a hybrid storage architecture that integrates Hyperledger Fabric and InterPlanetary File System (IPFS) technologies to manage digital land registry records securely, with integrity and traceability. In the proposed architecture, large land registry documents are stored on IPFS, while document hashes, content identifiers (CIDs) and transaction metadata are kept on the Hyperledger Fabric blockchain. This reduces the storage load on the blockchain while preserving document integrity, transaction immutability and record traceability.

The proposed architecture has the following objectives:

- Storing large PDF documents on IPFS rather than on the blockchain,
- Verifying document integrity using cryptographic methods,

- Preventing unauthorised users from creating records,
- Managing title deed transactions in a secure, immutable and traceable manner.

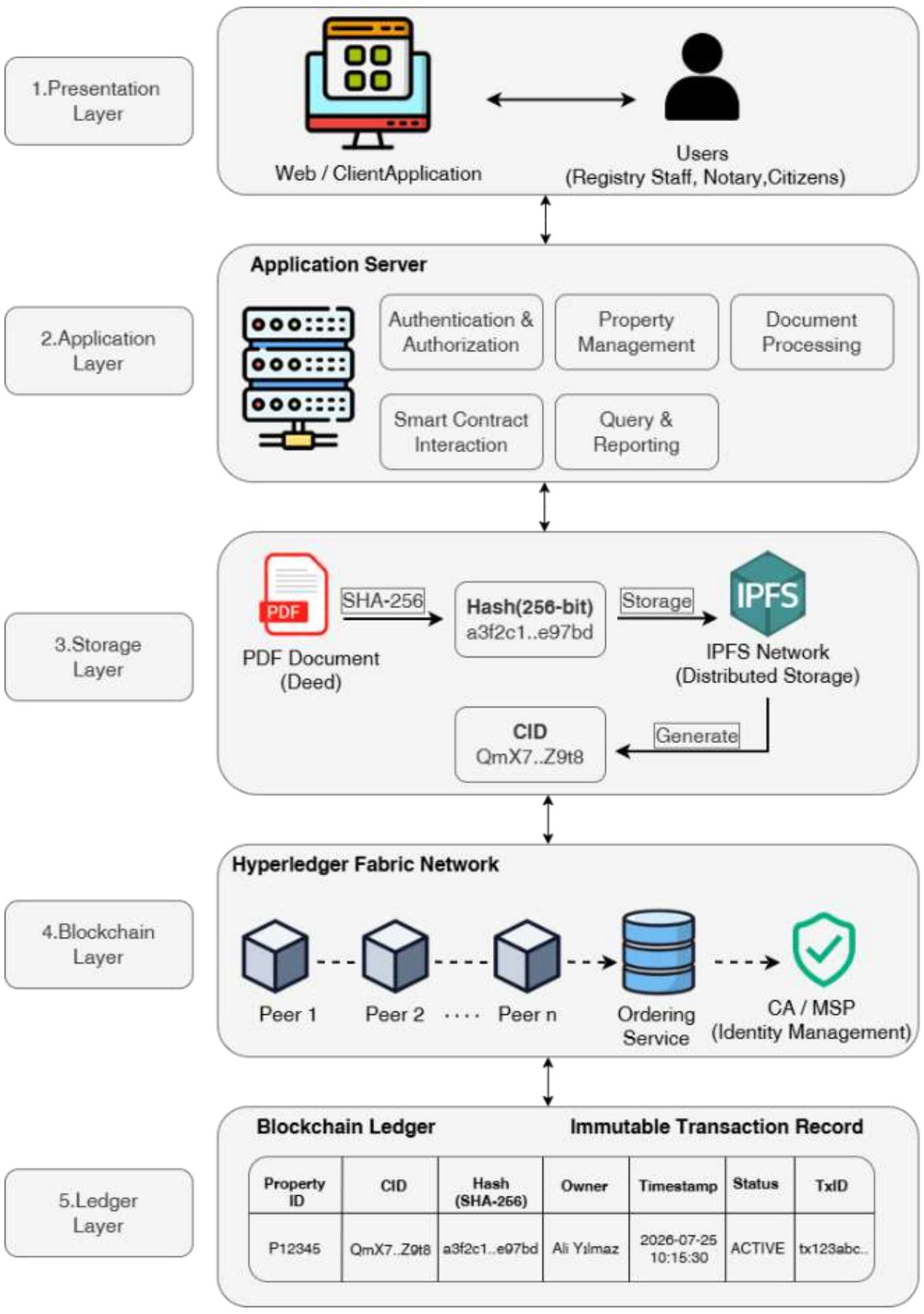

**Figure 1. Proposed Hybrid Storage Architecture**

Figure 1 shows the layered architecture of the proposed system. The architecture consists of the client application, application server, IPFS storage network, Hyperledger Fabric network, and distributed ledger layers.

Users access the system via the web application, while the application server handles authentication, authorisation, and transaction management through smart contracts. Title deeds are stored on IPFS, and the generated CID, SHA-256 hash, and transaction metadata are recorded on the Hyperledger Fabric network. This structure allows efficient off-chain storage of large documents while retaining only the information necessary for verification on the blockchain.

## A. System Model

The proposed system consists of the components $S = \{U, D, B, I, L\}$.

Here, $U = \{u_1, u_2, \ldots, u_n\}$ represents the users performing transactions on the system, $\mathrm{D} = \{d_1, d_2, \ldots, d_m\}$ represents the title deeds, $B$ represents the Hyperledger Fabric blockchain network, $I$ represents the IPFS storage network, and $L$ represents the blockchain records.

Each title deed is defined as $d_i = (DID_i, PID_i, pdf_i, m_i, h_i, CID_i)$.

Here, $DID_i$ represents the document $ID, PID_i$ the property $ID$, $pdf_i$ the PDF file, and $m_i$ the document metadata.

To verify the integrity of the document, the hash value $h_i = \text{SHA}-256(pdf_i)$ is calculated using the SHA-256 algorithm.

On the IPFS network, the document's content identifier is created as $CID_i = IPFS(pdf_i)$.

The record stored on the blockchain is defined as $l_i = (DID_i, PID_i, CID_i, h_i, t_i, s_i)$. Here, $DID_i$ represents the document $ID, PID_i$ represents the property $ID, h_i$ represents the SHA-256 hash, $t_i$ represents the timestamp, and $s_i$ represents the transaction status. Thanks to this structure, large PDF files are stored on IPFS, while only the metadata necessary for verification is kept on the blockchain.

## B. Hybrid Storage Architecture

In the proposed architecture, storage is handled in two layers: IPFS and Hyperledger Fabric. Large title deeds are stored on IPFS using a content-based addressing mechanism, while only the SHA-256 hash, CID, and transaction metadata of each document are stored on the Hyperledger Fabric blockchain. This approach reduces the storage load on the blockchain while ensuring verification of document integrity.

In the classical blockchain approach, the storage requirement is expressed as $S_{BC} = N \times S_d$, where $N$ is the number of documents and $S_d$ is the average document size. In the proposed architecture, since only metadata is stored on the blockchain, the storage requirement is calculated as $S_{Hybrid} = N \times S_m$, where $S_m$ is the metadata size of a document. Since $S_m \ll S_d$, it follows that $S_{Hybrid} \ll S_{BC}$, significantly reducing the storage load on the blockchain.

## C. Transaction Workflow

This section describes the process of performing a land registry transaction in the proposed hybrid architecture. The transaction flow consists of four basic stages: user authentication, document integrity verification, document storage on IPFS, and record creation on the Hyperledger Fabric network. For a transaction to be recorded on the blockchain, the following validation condition must be met: $Valid(tx) = Auth(u) \wedge Verify_{Hash}(d) \wedge Verify_{CID}(d) \wedge Endorsement(tx)$.

If the condition is not met, the transaction is terminated and no entry is recorded in the distributed ledger. The proposed transaction flow is shown in Algorithm 1.

*Algorithm 1 Proposed Hybrid Property Registration Algorithm*

**Input:** $u$: Authorized user; $d$: Property document (PDF)

**Output:** $txID$: Transaction identifier; $CID$: IPFS Content Identifier

$\text{Authenticate}(u)$

$\text{Authorize}(u)$

**If** authentication or authorization fails **then**

**Return** ERROR

**End if**

$h \leftarrow \text{SHA256}(d)$

$CID \leftarrow \text{IPFS_Add}(d)$

$d' \leftarrow \text{IPFS_Get}(CID)$

$h' \leftarrow \text{SHA256}(d')$

**If** $h \neq h'$ **then**

**Return** INTEGRITY ERROR

**End if**

$tx \leftarrow (UID, PID, DID, CID, h, t, s)$

$proposal \leftarrow \text{GenerateProposal}(tx)$

$endorsements \leftarrow \text{ExecuteEndorsement}(proposal)$

**If** endorsements do not satisfy policy **then**

**Return** ENDORSEMENT ERROR

**End if**

$orderedTx \leftarrow \text{OrderingService}(proposal)$

$validatedTx \leftarrow \text{PeerValidation}(orderedTx)$

$txID \leftarrow \text{CommitLedger}(validatedTx)$

**Return** $(txID, CID)$

Algorithm 1 calculates the SHA-256 hash of the uploaded PDF document after user authentication and authorisation, saves the document to the IPFS network, and generates a CID. The document is then revalidated, and if the integrity check is successful, a transaction recommendation is generated using the CID, SHA-256 hash, and transaction metadata. Transactions that meet the endorsement policy are recorded on the Hyperledger Fabric blockchain via the Ordering Service. Thus, only transactions initiated by authenticated users and that pass integrity verification are added to the distributed ledger.

## D. Security Model

The security of the proposed architecture relies on four fundamental mechanisms: authentication, document integrity, transaction immutability, and availability.

### *Authentication and Authorization*

Using the Hyperledger Fabric Membership Service Provider (MSP) infrastructure, only authorised users can access the system and initiate transactions. Thanks to the role-based authorisation mechanism, each transaction is verified against the user’s permissions.

### *Document Integrity*

Document integrity is verified using both the SHA-256 hash and the IPFS CID.

$$\text{Integrity}(d_i) = \begin{cases} 1, & SHA256(pdf_i) = h_i \wedge CID(pdf_i) = CID_i \\ 0, & \text{otherwise.} \end{cases}$$

Any changes made to the document will cause $SHA256(pdf_i') \neq h_i$ and $CID(pdf_i') \neq CID_i$, resulting in validation failure.

### *Transaction Immutability*

Transaction records are added to the distributed ledger through Hyperledger Fabric's endorsement, ordering, and validation mechanisms. This prevents unauthorised modification of committed records and preserves the traceability of transaction history.

*Availability*

In the proposed architecture, document availability is enhanced by IPFS's distributed content addressing mechanism. Because the same document can be stored on multiple IPFS nodes, access to it is not blocked if a single node goes offline. Documents are accessed from the appropriate nodes on the network using their CID value. Therefore, the system reduces the single point of failure problem that can occur with centralised file servers.

System availability can be expressed as: $Availability = 1 - P_{allnodesfail}$. Here, $P_{allnodesfail}$ represents the probability of all IPFS nodes hosting the document becoming unavailable simultaneously. If a document is stored on $k$ independent nodes, availability can be expressed as $Availability = 1 - p^k$, where $p$ is the probability of a single node failing and $k$ is the number of IPFS nodes storing the document.

This equation shows that node replication improves system availability.

## E. Architectural Advantages

The main advantages of the proposed architecture are summarised below:

- Large documents are stored on IPFS.
- Only the SHA-256 hash, CID, and transaction metadata are stored on the blockchain.
- Document integrity is verified using both SHA-256 and CID.
- Due to Hyperledger Fabric’s permissioned structure, only authorised users can perform transactions.
- Smart contracts automate the transaction verification process.
- Blockchain records are stored in an immutable and traceable manner.
- The proposed architecture has been implemented in a working web-based prototype.

# IV. SECURITY AND FUNCTIONAL EVALUATION

## A. Security Assumptions

The security analysis of the proposed hybrid architecture is based on the security features of SHA-256, IPFS and Hyperledger Fabric. The formal analysis presented in this section was conducted under the following assumptions.

*Assumption 1 (Collision Resistance of SHA-256)*

The SHA-256 hash function is assumed to be collision-resistant. In other words, the probability of finding two distinct documents $D_1 \neq D_2$ such that $H(D_1) = H(D_2)$ within a practical computational timeframe is negligible. This assumption is based on the SHA-256 security properties defined in the FIPS 180-4 standard.

*Assumption 2 (Second-Preimage Resistance)*

The SHA-256 function is considered resistant to second-preimage attacks. Therefore, it is computationally impractical for an attacker to create a different document that produces the same hash value. Mathematically, the probability of finding a document $D'$ satisfying the conditions $H(D) = H(D')$ and $D \neq D'$ is negligible.

*Assumption 3 (Correctness of IPFS Content Addressing)*

The IPFS content-addressing mechanism is assumed to be deterministic under a fixed import configuration. Identical document content produces the same CID, while a modification to the document content results in a different CID except with negligible probability: $D_1 = D_2 \Rightarrow CID(D_1) = CID(D_2)$.

*Assumption 4 (Security of Permissioned Blockchain)*

Only authorised users with a valid digital certificate are assumed to be able to initiate transactions on the Hyperledger Fabric network. It is further assumed that the endorsement policy, ordering service, and block validation mechanisms function correctly. Consequently, only transactions that successfully pass the validation process are added to the distributed ledger.

*Assumption 5 (Correctness of Document Registration Validation)*

The registration procedure correctly computes the SHA-256 digest and IPFS CID of the uploaded document and verifies their consistency with the document retrieved from IPFS before transaction submission. The verified digest and CID are bound to the same transaction payload and remain unchanged throughout endorsement, ordering, and validation. A transaction is accepted as a valid registration only if these checks and the applicable endorsement policy are satisfied.

## B. Formal Definitions

This section defines the fundamental entities and verification conditions used in the proposed hybrid land registry system. The theorems presented in the next section are based on these definitions.

*Definition 1 (Registration Transaction)*

A land registry transaction is defined as $tx = (UID, PID, DID, CID, h, t, s)$. Here,$UID$ represents the user ID.

*Definition 2 (Valid Registration)*

A registration process is only considered valid when user authorisation, SHA-256 verification, and CID verification are all satisfied.

$Valid(tx) = Auth(u) \wedge Verify_{Hash}(d) \wedge Verify_{CID}(d) \wedge Endorsement(tx)$.

Here, $Auth(u)$ represents user authorisation, $Verify_{Hash}(d)$ represents SHA-256 verification, and $Verify_{CID}(d)$ represents $CID$ verification. The transaction is recorded on the blockchain only if $Valid(tx) = 1$.

*Definition 3 (Verification Function)*

The document validation function is defined as

$$Verify(d) = \begin{cases} 1, & H(d) = h_{BC} \wedge CID(d) = CID_{BC} \\ 0, & \text{otherwise.} \end{cases}$$

Here, H denotes the SHA-256 hash function. The verification function checks whether the submitted document matches the hash and CID stored in the corresponding blockchain record.

## C. Theorems and Security Proofs

This section formally analyses the fundamental security characteristics of the proposed hybrid architecture. The theorems presented are based on the security assumptions defined in Section IV-A and the definitions given in Section IV-B.

*Theorem 1 (End-to-End Integrity Preservation)*

Assumptions 1–3 ensure the integrity of any document successfully saved to the system. Any changes made to the document after saving are detected during the verification phase, except in negligible cases.

$$Verify(d) = 1 \Rightarrow d \equiv d_{BC}$$

Here, $d \equiv d_{BC}$ denotes cryptographic equivalence, i.e. equality of both the SHA-256 digest and the IPFS content identifier.

*Proof*

When a document is uploaded to the system, a SHA-256 hash value $h = H(D)$ and an IPFS content identifier CID(D) are generated and recorded on the blockchain. According to Assumption 1 and Assumption 2, it is not computationally feasible for different contents to produce the same hash value. According to Assumption 3, any change in the document content will generate a different CID. Therefore, since both the SHA-256 hash and the CID of a modified document will not match the values recorded on the blockchain, verification will fail. Thus, any attempt to modify the document after recording is detected, except with negligible probability.

*Theorem 2 (Registration Correctness)*

Under Assumptions 3–5, every transaction committed as a valid registration contains the SHA-256 digest and IPFS CID verified for the document at registration time.

$$CommitValid(tx) \Rightarrow \left[H\left(d_{\text{reg}}\right) = h_{tx} \land \text{CID}\left(d_{\text{reg}}\right) = CID_{tx}\right]$$

Here, $d_{\text{reg}}$ denotes the document verified at registration time, while $h_{tx}$ and $CID_{tx}$ denote the SHA-256 digest and *CID* stored in transaction *tx*. $CommitValid(tx)$ indicates that the transaction has been committed as a valid registration.

*Proof*

By Assumption 5, the registration procedure verifies the SHA-256 digest and CID of the document and binds these verified values to the transaction payload. By Assumption 4, endorsement, ordering, and validation preserve this binding, and only transactions satisfying the required registration checks are accepted as valid registrations. Under Assumption 3, the CID is reproducible using the same IPFS import configuration. Therefore, every transaction committed as a valid registration contains the digest and CID verified for the document at registration time.

## D. Functional Validation

This section demonstrates the functional validation of the proposed hybrid architecture using the developed web-based prototype. The aim is to validate, on a real system, the security features formally analysed in the previous section.

The prototype successfully performs user authentication, document uploading, SHA-256 hash generation, document storage on IPFS, CID generation, and record insertion into the Hyperledger Fabric network. After each operation, integrity verification is carried out by comparing the records stored on the blockchain with the document on IPFS. The test scenarios used for the functional validation are presented in Table 1.

*Table 1. Functional Validation Result*

| Test Scenario | Validation Output | Result |
| --- | --- | --- |
| User authentication | MSP authentication successful | ✓ |
| PDF upload | File successfully uploaded to IPFS | ✓ |
| Generated CID | QmX7J2e8L6Vv...Z9t8 | ✓ |
| SHA-256 digest | a3f2c18d3a2f4b...e97bd | ✓ |
| Blockchain transaction | TxID: tx123abc8f1d0...7e53 | ✓ |
| Ledger commit | Transaction successfully committed | ✓ |
| Document verification | Hash and CID matched | ✓ |

As shown in Table 1, all processes – user authentication, document upload, CID generation, SHA-256 hash generation, blockchain registration, and document verification – were successfully completed. Furthermore, document modifications were detected during the verification phase, and registration attempts initiated by unauthorised users were blocked by the Hyperledger Fabric Membership Service Provider (MSP) mechanism. These results demonstrate that the proposed architecture protects document integrity and record accuracy, supporting the formal security analysis presented in the previous section.

## E. Security Discussion

The proposed hybrid architecture securely and verifiably manages large title deeds by integrating Hyperledger Fabric’s permissioned blockchain infrastructure with IPFS’s content-based distributed storage mechanism. The formal security analysis and functional validation results presented in previous sections show that the proposed architecture preserves document integrity and ensures record accuracy. In the proposed architecture, only the SHA-256 hash value, CID information, and transaction metadata are stored on the blockchain, while large PDF documents are stored on IPFS. This approach reduces the storage load on the blockchain while enabling reliable verification of document integrity. Comparative security features of the proposed architecture and existing approaches are summarised in Table 2.

*Table 2. Security Comparison of Property Registration Approaches*

| Security Property | Conventional Database | On-chain document storage | Proposed Hybrid Architecture |
| --- | --- | --- | --- |
| Tamper resistance | Limited | High | High |
| Distributed document storage | No | Limited | Yes |
| Integrity verification | Hash only | Hash | SHA-256 + CID |
| Access control | Centralized | Depends on platform | MSP-based |

| Security Property | Conventional Database | On-chain document storage | Proposed Hybrid Architecture |
| --- | --- | --- | --- |
| | | | permissioned access |
| Immutable transaction history | No | Yes | Yes |
| Large document management | Limited | Inefficient | Efficient |

The security of the proposed system relies on the cryptographic properties of SHA-256, the content-addressing mechanism of IPFS, and the permissioned networking model of Hyperledger Fabric. As this study focuses on security features and functional validation, performance, scalability, and network latency have not been evaluated. These aspects will be addressed in future work.

## V. CONCLUSION AND FUTURE WORK

This study proposes a permissioned, blockchain-based hybrid land registry system that integrates Hyperledger Fabric and IPFS technologies. In the proposed architecture, large land deeds are stored on IPFS, while SHA-256 hashes, content identifiers (CIDs), and transaction metadata are recorded on the Hyperledger Fabric blockchain. This approach reduces the storage load on the blockchain while ensuring document integrity, record immutability, and transaction traceability. The feasibility of the architecture has been demonstrated through functional validation tests performed on a web-based prototype. Furthermore, a formal security analysis based on the security properties of SHA-256, IPFS, and Hyperledger Fabric shows that the system ensures document integrity and record accuracy. Functional validation results also support these security properties at the application level. This study focuses on the design, implementation, and security validation of the secure hybrid storage architecture. Therefore, performance, scalability, and the evaluation of different network configurations are outside its scope. Future studies will evaluate the architecture in multi-organisation Hyperledger Fabric networks, analyse different endorsement policies, conduct performance tests under varying document sizes and transaction loads, and examine its integration with electronic identity authentication infrastructures and national e-government systems.